\documentclass[aps,prl,twocolumn,superscriptaddress,longbibliography]{revtex4-2}
\usepackage{graphicx}
\usepackage{amssymb,amsmath}
\usepackage{bm}
\usepackage{dcolumn}
\usepackage{float}
\usepackage[OT1]{fontenc} 
\usepackage{url}
\usepackage{mathrsfs}
\usepackage{slashed,comment}
\usepackage{color}
\usepackage{verbatim}
\usepackage{enumitem}
\usepackage{multirow}
\usepackage{soul,physics}
\usepackage[driverfallback=dvipdfm]{hyperref}
\hypersetup{pdfpagemode=FullScreen,colorlinks=true,breaklinks,urlcolor=blue,linkcolor=blue,citecolor=blue}

\usepackage{subfigure}
\usepackage{amssymb}
\usepackage{bm}
\usepackage{graphicx}
\usepackage{amsmath,amssymb}

\usepackage{pifont}

\begin{document}
 
  \title{Achieving New Efimov Scaling Laws via Density-of-States Engineering }
  \author{Ning Sun}
  \affiliation{State Key Laboratory of Surface Physics \& Department of Physics \& Center for Field Theory and Particle Physics, Fudan University, Shanghai, 200438, China}
  \affiliation{Department of Physics, The University of Hong Kong, Hong Kong, China}

  \author{Pengfei Zhang}
  \thanks{PengfeiZhang.physics@gmail.com}
  \affiliation{State Key Laboratory of Surface Physics \& Department of Physics \& Center for Field Theory and Particle Physics, Fudan University, Shanghai, 200438, China}
  \affiliation{Hefei National Laboratory, Hefei 230088, China}

  \date{\today}

  \begin{abstract}
  Universal few-body bound states have attracted considerable attention in atomic and nuclear physics because their spectra obey scaling laws that are insensitive to microscopic details. In the celebrated Efimov effect, the binding energies of an infinite tower of three-body bound states decrease exponentially with the level index $n$. Subsequent studies uncovered the semisuper and super Efimov effects, in which the binding energies decrease exponentially with $n^2$ and doubly exponentially with $n$, respectively. A central question is whether three-body spectra can exhibit universal scaling laws beyond these three cases. In this Letter, we address this question by considering two identical bosons interacting resonantly with a third particle at a single point in two dimensions. Using a renormalization group analysis, we demonstrate that logarithmic corrections to the local densities of states induced by long-range hopping and a local potential give rise to five new scaling laws. In four cases, which we collectively call the modified semisuper Efimov effect, the binding energies decrease exponentially with $n^2\ln n$, $n^2(\ln n)^2$, $n^4$, or $n^4(\ln n)^4$. Remarkably, in the fifth case, the binding energies decrease triply exponentially with $n$, a phenomenon termed the hyper Efimov effect. We demonstrate these predictions by numerically solving the three-body bound-state equation. Our results reveal an intriguing connection between the single-particle spectrum and few-body universality, opening new avenues for realizing exotic bound states in quantum simulators.
  \end{abstract}
    
  \maketitle

  \emph{\color{blue}Introduction.---} In three dimensions, the low-energy scattering of two identical bosons with short-range interactions is governed by a single parameter, the $s$-wave scattering length~\cite{landau2013quantum}. At resonance, the scattering length diverges, and the two-body problem exhibits continuous scale invariance. Interestingly, as Efimov first showed in 1970~\cite{EFIMOV1970563}, adding a third boson reduces the continuous scaling symmetry to a discrete one, giving rise to an infinite tower of bound states. A three-body parameter sets the overall energy scale, while the ratio of successive binding energies approaches a universal constant. Such discrete scale invariance manifests itself as a limit cycle in the renormalization group (RG) flow of the three-body coupling~\cite{Bedaque1999,Chen2025Exact,Chen2026Cycle}. Owing to its universality, the Efimov effect has attracted considerable attention in atomic, nuclear, particle, and condensed matter physics~\cite{Hammer:2005bp,Nielsen:2001hbm,Ferlaino2010FortyYO,Braaten:2006vd,Hammer:2010kp,Nishida:2012hf,Naidon:2016dpf,sciadvaau5096,Kievsky:2021ghz,ZHANG2019289}. Experimental signatures of Efimov states have been observed in ultracold atomic gases~\cite{2006Natur.440..315K,PhysRevLett.112.190401,PhysRevLett.112.250404,PhysRevLett.113.240402} and in the helium trimer~\cite{doi:10.1126/science.aaa5601}. Theoretical studies have further extended Efimov physics to systems in mixed dimensions~\cite{Nishida:2011ew,PhysRevLett.101.170401,PhysRevA.79.060701} and long-range spin models~\cite{Sun2026Chain,Huo2026}.
 
  More intriguingly, the binding energies of an infinite tower of universal three-body bound states need not form a geometric sequence, motivating the search for new scaling laws beyond the conventional Efimov paradigm. To characterize different scaling laws, we introduce $X_n\equiv\ln(E_0/B_n)$, where $B_n$ is the binding energy of the $n$-th state and $E_0$ is a microscopic energy scale. In 2013, Nishida, Moroz, and Son showed that the binding energies of three identical fermions at a $p$-wave resonance in two dimensions decrease doubly exponentially with $n$, i.e., $\ln X_n\propto n$~\cite{Nishida2013Super,Gao2015}. Signatures of this super Efimov effect have been predicted in the radio-frequency spectrum of two-dimensional Fermi gases through the three-body contact~\cite{Zhang2017Contact}. An intermediate scaling, $X_n\propto n^2$, characterizes the semisuper Efimov effect~\cite{Nishida2017Semisuper,Nishida2025Pair}. Although originally predicted for four bosons at a three-body resonance in two dimensions, this effect can also emerge in three-body systems with resonant two-body interactions alone~\cite{Zhang2017Mixed}. The same quadratic dependence on $n$ was recently obtained in a long-range spin chain with an impurity~\cite{Sun2026Impurity}. Nevertheless, it remains an open question whether three particles with resonant two-body interactions can exhibit universal scaling laws beyond these three known cases.
  
  \begin{table}[t]
  \caption{Trimer spectra at the two-body resonance, with $X_n=\ln(E_0/B_n)$. Two bosons have isotropic $1/r^4$ hopping and experience a local potential $U$. The index $m\in\{0,1,2\}$ counts the number of spatial directions along which the dispersion of the third particle acquires a logarithmic correction (see main text).}
  \label{tab:trimer-scaling}
  \begin{ruledtabular}
  \renewcommand{\arraystretch}{1.20}
  \begin{tabular}{cccc}
  Type & $m$ & $U$ & Universal scaling \\
  \hline
  \multirow{4}{*}[-2pt]{\shortstack{Modified Semisuper\\ Efimov}}
  & $0$ & $=0$  & $X_n\propto n^2\ln n$ \\
  & $0$ & $>0$ & $X_n\propto n^2(\ln n)^2$ \\
  & $1$ & $=0$  & $X_n\propto n^4$ \\
  & $1$ & $>0$ & $X_n\propto n^4(\ln n)^4$ \\
  \hline
  Super Efimov& $2$ & $=0$ & $\ln X_n\propto n$ \\
  \hline
  Hyper Efimov & $2$ & $>0$ & $\ln\ln X_n\propto n$ \\
  \end{tabular}
  \end{ruledtabular}
  \end{table}

  In this Letter, we demonstrate that resonant two-body interactions can give rise to five new scaling laws for universal three-body bound states (see TABLE~\ref{tab:trimer-scaling}). Specifically, we consider two identical bosons interacting resonantly with a third particle at a single point in two dimensions. By analyzing the Wilsonian RG flow of the atom--dimer coupling, we establish a direct connection between the low-energy behavior of the local densities of states and the scaling of three-body binding energies, which enables us to explore few-body universality by engineering the single-particle Hamiltonians. In particular, we show that new scaling laws arise from logarithmic corrections to the local densities of states induced by long-range hopping and a local repulsive potential. Four of these scaling laws lie between those of the semisuper and super Efimov effects. We collectively refer to these four cases as the modified semisuper Efimov effect. Remarkably, in the fifth case, the binding energies decrease triply exponentially with $n$, a phenomenon termed the hyper Efimov effect. Our results open new avenues for realizing exotic bound states in quantum simulators.

  \emph{\color{blue}Setup and two-body scattering.---} We consider a quantum system consisting of two species of particles, $A$ and $D$. The $A$ particles are identical bosons, while the statistics of $D$ are irrelevant to our discussion. The six cases listed in TABLE~\ref{tab:trimer-scaling} differ in their single-particle spectra, which we leave unspecified for now. We assume that there is no direct interaction between the $A$ bosons and that $A$ and $D$ interact only when both particles are at the origin. To describe this interspecies interaction, we introduce a local dimer field $d$ for the $AD$ pair~\cite{Hammer:2005bp}. The resulting interaction part of the Lagrangian reads
  \begin{equation}\label{eq:lagrangian}
  L_{\text{int}}=\frac{\bar d d}{g}-(\bar d\psi_D\psi_A+\mathrm{H.c.})
-v_{3}\bar d\bar\psi_A\psi_A d .
  \end{equation}
  Here, $\psi_j\equiv\psi_j(\mathbf{0},t)$ with $j\in\{A,D\}$ denotes the annihilation field of species $j$ at the origin. Since the interspecies interaction is restricted to a single point, the dimer field $d$ depends only on time. We also include a local interaction between an $A$ atom and the dimer to renormalize the three-body scattering amplitude. This interaction naturally emerges under the RG flow even if $v_3$ vanishes in the microscopic model.

\begin{figure}[t]
  \centering
  \includegraphics[width=\columnwidth]{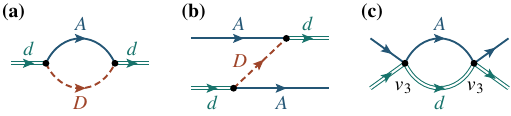}
  \caption{Feynman diagrams for two- and three-body scattering. (a) Dimer self-energy. (b) Exchange of a $D$ atom in the energy shell. (c) An $A$ atom in the shell propagates together with a fully dressed dimer, yielding the $v_3^2$ term in the Wilsonian RG equation. Solid, dashed, and double lines represent $A$ particles, $D$ particles, and dimers, respectively.}
  \label{fig:trimer-diagrams}
  \end{figure}

  We first analyze two-body scattering between $A$ and $D$ in vacuum by calculating the full dimer propagator $T(t)\equiv-i\langle\mathcal{T}d(t)\bar{d}(0)\rangle$, where $\mathcal{T}$ denotes the time-ordering operator. Since both atoms must return to the origin between successive scattering events, the dimer self-energy involves only the local single-particle Green's functions $G_j(t)\equiv-i\langle\mathcal{T}\psi_j(t)\bar{\psi}_j(0)\rangle$, whose Fourier transforms admit the spectral representation~\cite{altland2010condensed}
  \begin{equation}\label{eq:local-green}
  G_j(\omega)=\int_{-\infty}^\infty d\epsilon\,\frac{\rho_j(\epsilon)}{\omega_+-\epsilon}.
  \end{equation}
  Here, $\omega_+\equiv\omega+i0^+$, and $\rho_j(\epsilon)$ denotes the local density of states of species $j$ at the origin. We set the single-particle thresholds of both species to zero. The dimer propagator is dressed by the self-energy diagram shown in FIG.~\ref{fig:trimer-diagrams}(a), which is given by
  \begin{equation}
  \Pi(E)=i\int\frac{dq_0}{2\pi}\,G_A(q_0)G_D(E-q_0)=\int d\omega\,\frac{\rho_{AD}(\omega)}{E_+-\omega},
  \end{equation}
  where $\rho_{AD}(\omega)=\int d\epsilon\,\rho_A(\epsilon)\rho_D(\omega-\epsilon)$ is the local density of states of a noninteracting $AD$ pair. This leads to the full dimer propagator
  \begin{equation}
  T(E)^{-1}=g^{-1}-\Pi(E).
  \end{equation}
  We focus on the scenario in which two-body scattering is resonant. This occurs when a bound state reaches the continuum threshold, i.e., $T^{-1}(0)=0$. For each choice of the single-particle Hamiltonians, we therefore tune $g$ to its critical value $g_c$, determined by $g_c^{-1}=\Pi(0)$, with an implicit energy cutoff whenever necessary. For later convenience, we write the resonant dimer propagator at negative energy $E=-e<0$ as:
  \begin{equation}\label{eq:resonant-dimer}
  T(-e)=-\frac{1}{e\,h(e)},\qquad
  h(e)=\int d\omega\,\frac{\rho_{AD}(\omega)}{\omega(\omega+e)}.
  \end{equation}

  \emph{\color{blue}Wilsonian RG for the three-body problem.---} We are now ready to analyze the three-body problem of two $A$ bosons and a single $D$ particle by considering the scattering between an $A$ atom and the dimer described by the field $d$. The scaling of the three-body binding energies is encoded in the sequence of divergences of the running atom--dimer coupling $v_3$, with each divergence signaling the emergence of a new three-body bound state~\cite{Hammer:2005bp}. In particular, a perturbative Wilsonian RG analysis yields asymptotically exact scaling laws for both the semisuper and super Efimov effects~\cite{Zhang2017Contact,Nishida2017Semisuper,Zhang2017Mixed}. We therefore adopt the same approach here.

  In the Wilsonian RG approach, we study the evolution of $v_3$ by integrating out single-particle states in the energy shell $\Lambda e^{-ds}<\epsilon<\Lambda$, where $\Lambda=E_0e^{-s}$ is a running cutoff. The leading contributions come from the two diagrams shown in FIG.~\ref{fig:trimer-diagrams}(b) and (c), each of which involves a single integration over the energy shell. In FIG.~\ref{fig:trimer-diagrams}(b), the incoming dimer dissociates into an $A$ particle and a $D$ particle. The latter combines with the incoming $A$ particle to form the outgoing dimer. Interestingly, although this is a tree-level diagram, we still need to integrate over the spectrum of the exchanged $D$ particle since the interaction at the origin breaks translational invariance. Setting all external energies to zero, we obtain 
  \begin{equation}\label{eq:rg-exchange}
  dv_3^{(b)}=-\int_{\Lambda e^{-ds}}^\Lambda d\epsilon\,\frac{\rho_D(\epsilon)}{\epsilon}.
  \end{equation}
  This process generates an atom--dimer interaction even when the bare coupling $v_3$ vanishes. In FIG.~\ref{fig:trimer-diagrams}(c), an $A$ atom propagates together with a fully dressed dimer between two successive scattering events. This gives
  \begin{equation}\label{eq:rg-loop}
  \begin{aligned}
  dv_3^{(c)}=v_3^2\int_{\Lambda e^{-ds}}^\Lambda d\epsilon\,\rho_A(\epsilon)T(-\epsilon).
  \end{aligned}
  \end{equation}
  Combining the two contributions and substituting Eq.~\eqref{eq:resonant-dimer}, we obtain the Wilsonian RG equation
  \begin{equation}\label{eq:wilson-rg}
  \frac{dv_3}{ds}=-\rho_D(\Lambda)-\frac{\rho_A(\Lambda)}{h(\Lambda)}v_3^2.
  \end{equation}
  According to Eq.~\eqref{eq:resonant-dimer}, $h(\Lambda)$ is determined by the local density of states of a noninteracting $AD$ pair, $\rho_{AD}(\omega)$, which is itself the convolution of $\rho_A$ and $\rho_D$. Equation~\eqref{eq:wilson-rg} therefore establishes a direct connection between three-body physics and the local densities of states, allowing us to control the trimer spectrum by engineering the single-particle spectra. We further note that the overall normalization of each local density of states is irrelevant to the universal scaling of the trimer spectrum, since Eq.~\eqref{eq:wilson-rg} is invariant under the transformations $\rho_j(\epsilon)\rightarrow c_j\rho_j(\epsilon)$ and $v_3\rightarrow c_Dv_3$ for arbitrary positive constants $c_j$.

  To extract the scaling of the three-body binding energies from Eq.~\eqref{eq:wilson-rg}, we introduce the parametrization $v_3(s)=-S(s)\tan\phi(s)$, where $S(s)=\sqrt{\rho_Dh/\rho_A}$. Substituting this expression into Eq.~\eqref{eq:wilson-rg}, we obtain
\begin{equation}\label{eq:rg-phase}
\frac{d\phi}{ds}=k(s)-\frac{1}{2}\frac{d\ln S}{ds}\sin(2\phi),
\end{equation}
where $k(s)=\sqrt{\rho_A\rho_D/h}$. The advantage of this parametrization is that successive divergences of $v_3$ correspond to an increase of $\pi$ in $\phi$. The asymptotic scaling of the three-body binding energies can therefore be determined from the condition $\phi(X_n)\sim n\pi$. A further simplification arises when $|d\ln S/ds|\ll k(s)$ in the low-energy limit $s\rightarrow\infty$, in which case the second term in Eq.~\eqref{eq:rg-phase} can be neglected to leading order. This yields
\begin{equation}\label{eq:rg-quantization}
\phi(X_n)\sim\int^{X_n}ds\,\sqrt{\rho_A(\Lambda)\rho_D(\Lambda)/h(\Lambda)}\sim n\pi
\end{equation}
for large $n$. As a concrete example, we consider non-relativistic particles in two dimensions, for which the local densities of states $\rho_j(\epsilon)=\rho_j^0$ are constant for $\epsilon>0$. This leads to $\rho_{AD}(\omega)=\rho_A^0\rho_D^0\omega$ and $h(\Lambda)\simeq\rho_A^0\rho_D^0s$. Equation~\eqref{eq:rg-quantization} then gives $2\sqrt{X_n}\sim n\pi$, yielding $X_n\sim\pi^2n^2/4$. This reproduces the semisuper Efimov effect obtained in Ref.~\cite{Zhang2017Mixed}.

\emph{\color{blue}Engineering the densities of states.---} In the above example, the nontrivial scaling of the three-body binding energies originates from the logarithmic factor $h(\Lambda)\propto s$ in the denominator of the resonant two-body $T$ matrix. However, Eq.~\eqref{eq:rg-quantization} suggests that a richer variety of scaling laws can emerge by engineering the local single-particle densities of states $\rho_j(\Lambda)$. Of particular interest are systems in which $\rho_j(\Lambda)$ exhibits logarithmic scaling, introducing additional powers of $s$ into the integrand of Eq.~\eqref{eq:rg-quantization}. Such logarithmic corrections can arise from long-range hoppings~\cite{lepori2016effective,viyuela2016topological,jiang2016longlived}, as we now elaborate.

We first consider the $A$ bosons hopping on a two-dimensional square lattice with unit lattice spacing. For short-range hopping, the low-energy dispersion is quadratic in momentum, leading to a constant density of states as in the case of free nonrelativistic particles in two dimensions. We instead consider long-range hopping with an amplitude that decays as $1/r^\alpha$ at large distances. Specifically, we choose the single-particle dispersion
\begin{equation}\label{eq:dispersion-A}
\epsilon_A(\bm{q})=J\sum_{\bm{r}\neq\bm{0}}\frac{1-\cos(\bm{q}\cdot\bm{r})}{r^\alpha}.
\end{equation}
Here, the summation runs over all nonzero lattice vectors $\bm{r}$, and we have shifted the bottom of the band to zero. For $\alpha>4$, the expansion of Eq.~\eqref{eq:dispersion-A} at small $q$ still leads to a quadratic dispersion, while for $2<\alpha<4$, we have $\epsilon_A(\bm{q})\propto q^{\alpha-2}$. Of particular interest is the marginal case $\alpha=4$, where the coefficient of the quadratic term diverges logarithmically, leading to $\epsilon_A(\bm{q})\approx\frac{\pi Jq^2}{2}\ln\frac{1}{q}$. This logarithmic correction to the dispersion is also reflected in the local density of states
\begin{equation}\label{eq:bare-A}
\rho_A^{(0)}(\epsilon)=\int_{\mathrm{BZ}}\frac{d^2\bm{q}}{(2\pi)^2}\delta(\epsilon-\epsilon_A(\bm{q}))\approx\frac{1}{\pi^2J\ln(E_0/\epsilon)}.
\end{equation}
Here, the integration runs over the first Brillouin zone, and $E_0\propto J$ is a microscopic energy scale of order the bandwidth. For the remainder of this Letter, we fix $\alpha=4$ for the $A$ bosons.

Interestingly, the low-energy scaling of the local density of states can be further engineered by introducing a repulsive potential $U$ at the origin. The corresponding contribution to the Lagrangian reads $L_U=-U\bar\psi_A\psi_A$. Summing over repeated scattering events at the origin gives the single-particle Green's function $G_A^{(U)}(\omega)=G_A^{(0)}(\omega)/[1-UG_A^{(0)}(\omega)]$, where the superscript $(0)$ denotes the absence of the local potential. Using Eqs.~\eqref{eq:local-green} and \eqref{eq:bare-A}, we find that $G_A^{(0)}(\epsilon)\approx-\frac{1}{\pi^2J}\ln\ln(E_0/\epsilon)$ diverges as $\epsilon\rightarrow0^+$. Consequently, for any fixed $U>0$, the local density of states $\rho_A^{(U)}(\omega)=-\frac{1}{\pi}\mathrm{Im}\,G_A^{(U)}(\omega)$ exhibits an additional logarithmic suppression
\begin{equation}\label{eq:rho-A-U}
\rho_A^{(U)}(\epsilon)\sim\frac{\pi^2J}{U^2\ln(E_0/\epsilon)[\ln\ln(E_0/\epsilon)]^2}.
\end{equation}

We next consider the $D$ particle hopping on the same two-dimensional square lattice. We introduce three different hopping models, labeled by $m\in\{0,1,2\}$ in TABLE~\ref{tab:trimer-scaling}, for which the low-energy density of states scales as $\rho_D(\epsilon)\propto[\ln(E_0/\epsilon)]^{-m/2}$. For $m=0$, we consider nearest-neighbor hopping with amplitude $J$, leading to a constant density of states $\rho_D(\epsilon)\approx1/(4\pi J)$ at low energies. For $m=2$, we choose the same isotropic long-range hopping with $\alpha=4$ as for the $A$ bosons. The corresponding density of states is therefore given by Eq.~\eqref{eq:bare-A}. The intermediate case $m=1$ can be realized using an array of coupled one-dimensional chains. Specifically, we introduce long-range hopping with an amplitude decaying as $1/r^\beta$ along the $x$ direction while retaining nearest-neighbor hopping along the $y$ direction. The resulting single-particle dispersion reads
\begin{equation}\label{eq:dispersion-D}
\epsilon_D(\bm{q})=2J\sum_{r=1}^\infty\frac{1-\cos(q_xr)}{r^\beta}+2J(1-\cos q_y).
\end{equation}
Since the long-range hopping is restricted to one dimension, the marginal exponent is now $\beta=3$, for which the low-energy dispersion takes the form $\epsilon_D(\bm{q})\approx Jq_x^2\ln\frac{1}{|q_x|}+Jq_y^2$. Interestingly, the logarithmic correction appears only along one momentum direction, leading to a weaker logarithmic suppression of the density of states. Combining these three cases, we obtain
\begin{equation}\label{eq:rho-D}
\rho_D^{(m)}(\epsilon)\sim\frac{b_m}{[\ln(E_0/\epsilon)]^{m/2}},
\end{equation}
where $b_m=\{1/(4\pi J), 1/(2\sqrt{2}\pi J),1/(\pi^2J)\}$. Physically, $m$ counts the number of spatial directions along which the dispersion acquires a logarithmic correction.

\emph{\color{blue}Universal trimer spectra.---} We now illustrate how logarithmic corrections to the local densities of states give rise to the scaling laws summarized in TABLE~\ref{tab:trimer-scaling}~\footnote{We have also verified that introducing a local potential for the $D$ particle does not give rise to any new scaling laws.}. We focus on the first and last rows of the table and leave the derivations for the remaining cases in the Supplementary Material~\cite{SM}. We first investigate the case of $m=0$ and $U=0$, where only the $A$ bosons exhibit long-range hopping. Using Eqs.~\eqref{eq:bare-A} and \eqref{eq:rho-D}, we obtain
\begin{equation}\label{eq:pair-modified}
\rho_{AD}(\omega)\simeq b_0\int_0^\omega d\epsilon\,\rho_A^{(0)}(\epsilon)
\sim\frac{b_0\omega}{\pi^2J\ln(E_0/\omega)}.
\end{equation}
Substituting Eq.~\eqref{eq:pair-modified} into Eq.~\eqref{eq:resonant-dimer}, we obtain $h(\Lambda)\sim[b_0/(\pi^2J)]\ln s$. Consequently, we find $k(s)\sim1/\sqrt{s\ln s}$ and $S(s)\sim b_0\sqrt{s\ln s}$, which satisfy the condition $|d\ln S/ds|\ll k(s)$ in the low-energy limit $s\rightarrow\infty$. The scaling of the binding energies can therefore be determined from Eq.~\eqref{eq:rg-quantization}, which gives
\begin{equation}\label{eq:modified-semisuper}
\phi(X_n)\sim2\sqrt{\frac{X_n}{\ln X_n}}\sim n\pi,\qquad
X_n\sim\frac{\pi^2}{2}n^2\ln n.
\end{equation}
Here, we have used $\ln X_n\sim2\ln n$ in the second step. The additional factor of $\ln n$ originates from the logarithmic growth of $h(\Lambda)$ with $s$, giving rise to the modified semisuper Efimov effect. The remaining three scaling laws in this category can be derived in a similar manner.

Next, we consider $m=2$ and $U>0$, in which both species exhibit isotropic long-range hopping. Combining Eqs.~\eqref{eq:rho-A-U} and \eqref{eq:rho-D}, we find $\rho_{AD}(\Lambda)\sim\Lambda/[U^2s^2(\ln s)^2]$. The integral defining $h(\Lambda)$ now converges to a finite constant $h(0)$ as $\Lambda\rightarrow0$. Introducing the dimensionless parameter $c=1/[U^2h(0)]$, we obtain
\begin{equation}\label{eq:hyper-coefficients}
k(s)\sim {\sqrt{c}}/{(s\ln s)},\qquad
S(s)\sim{b_2}\ln s/{\sqrt{c}}.
\end{equation}
An important observation is that $d\ln S/ds$ and $k(s)$ are now of the same order. We therefore need to retain both terms in Eq.~\eqref{eq:rg-phase}. Defining $\eta=\ln\ln s$, we find that the RG equation for $\phi$ reduces to
\begin{equation}\label{eq:hyper-phase}
\frac{d\phi}{d\eta}=\sqrt{c}-\frac{1}{2}\sin(2\phi).
\end{equation}
As shown in the Supplementary Material~\cite{SM}, the condition $c>1/4$ is satisfied for any $U>0$ when both species have the dispersion in Eq.~\eqref{eq:dispersion-A}. Under this condition, $\phi$ increases monotonically with $\eta$, and successive divergences of $v_3$ are equally spaced in $\eta$ with a period
\begin{equation}\label{eq:hyper-period}
\Delta\eta=\int_0^\pi\frac{d\phi}{\sqrt{c}-\frac12\sin(2\phi)}
=\frac{\pi}{\sqrt{c-1/4}}.
\end{equation}
We thus obtain $\ln\ln X_n\sim\pi n/\sqrt{c-1/4}$. Remarkably, the trimer binding energies $B_n=E_0e^{-X_n}$ decrease triply exponentially with $n$, providing a physical realization of the hyper Efimov effect conjectured in Ref.~\cite{Nishida2017Semisuper}.

\begin{figure}[t]
  \centering
  \includegraphics[width=\columnwidth]{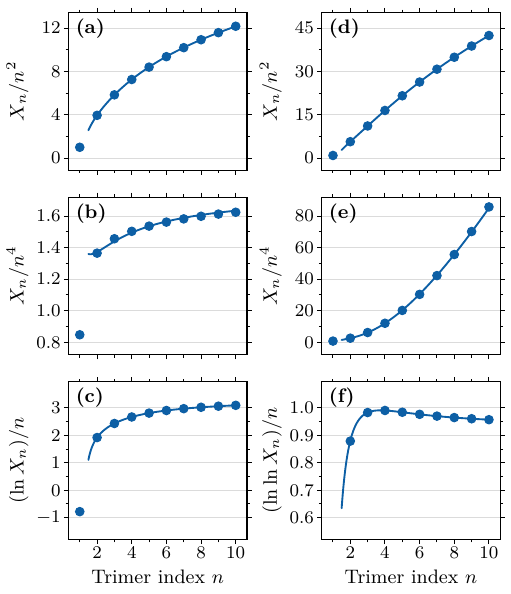}
  \caption{Trimer spectra at the $AD$ resonance for (a)--(c) $U=0$ and (d)--(f) $U=4J$. From top to bottom, the rows correspond to $m=0,1,2$. Filled circles show the STM results for $X_n=\ln(8J/B_n)$, with $n=1$ denoting the deepest trimer. Solid curves show the fits to the STM results for $2\leq n\leq10$, including finite-$n$ corrections as discussed in the main text.}
  \label{fig:trimers-scaling}
\end{figure}

\emph{\color{blue}Numerical demonstration.---} 
We now test the theoretical predictions by numerically solving the three-body problem for the six cases listed in TABLE~\ref{tab:trimer-scaling}. In each case, we tune the interspecies interaction to resonance and set the bare atom--dimer coupling $v_3$ to zero. At the energy $E=-B$ of a three-body bound state, the atom--dimer scattering amplitude exhibits a pole whose residue factorizes into the bound-state wavefunction and its complex conjugate. The reduced atom--dimer wavefunction $\varphi(B,\epsilon)$ satisfies the homogeneous Skorniakov--Ter-Martirosian (STM) equation~\cite{Skorniakov:1957kgi}
\begin{equation}\label{eq:stm}
\begin{aligned}
\varphi(B,\epsilon)={}\int d\epsilon'\,&\rho_A(\epsilon')T(-B-\epsilon')\\
&\times G_D(-B-\epsilon-\epsilon')\varphi(B,\epsilon').
\end{aligned}
\end{equation}
Here, the local densities of states are evaluated directly from the microscopic lattice model. We determine $B_n$ numerically by discretizing the integral kernel in Eq.~\eqref{eq:stm} and requiring that the $n$th largest eigenvalue of the resulting matrix equal unity. For $U>0$, we also include the contribution from the discrete single-particle state above the band in evaluating the local density of states of the $A$ bosons.

FIG.~\ref{fig:trimers-scaling} shows the numerical results for the first ten trimers. To make a quantitative comparison with the universal scaling laws in TABLE~\ref{tab:trimer-scaling}, we introduce fitting formulas that incorporate finite-$n$ corrections to the asymptotic scaling laws. For FIG.~\ref{fig:trimers-scaling}(a), (d), and (e), where the leading-order scaling is given by $X_n\sim A n^p(\ln n)^q$, we fit the STM results to
\begin{equation}\label{eq:fit-log}
X_n=A n^p\left[\ln n+\frac{q}{p}\ln\ln n+b+
\frac{d+f\ln n}{n}\right]^q,
\end{equation}
where $(p,q)=(2,1)$, $(2,2)$, and $(4,4)$, respectively. The leading coefficient $A$ is fixed by the RG analysis, and the $\ln\ln n$ term arises from the subleading correction obtained by inverting Eq.~\eqref{eq:rg-quantization}. The remaining coefficients $b$, $d$, and $f$ are fitting parameters. For the other three panels, we use (b) $X_n=A[(n-b)^2+d]^2$, (c) $X_n=e^{A(n-b)}+d$, and (f) $\ln X_n=e^{A(n-b)}+d$, where $A$ is again fixed by the RG analysis and $b$ and $d$ are fitting parameters. The excellent agreement between the fitting curves (solid lines) and the STM results in FIG.~\ref{fig:trimers-scaling} provides a clear demonstration of the predicted universal scaling laws for the trimer spectra.

\emph{\color{blue}Discussions.---} In this Letter, we demonstrate that engineering the local densities of states provides a systematic way to explore new scaling laws for universal few-body bound states. By analyzing the Wilsonian RG flow of the atom--dimer coupling, we establish a direct connection between the single-particle spectra and the scaling of three-body binding energies. For particles with long-range hopping in two dimensions, we obtain five new scaling laws, including four distinct manifestations of the modified semisuper Efimov effect and the hyper Efimov effect. Our results are also relevant to recent advances in quantum simulators, where spin models with long-range interactions have been realized in trapped-ion systems~\cite{RevModPhys.93.025001,Foss-Feig:2024blk,Zhang:2017kde,Joshi:2021fno} and Rydberg atom arrays~\cite{Bluvstein:2021aa,Ebadi:2022aa,Chen2023Dipolar}. In particular, the recent observation of two-magnon bound states in a trapped-ion quantum simulator~\cite{PhysRevX.13.031017} motivates further exploration of exotic few-body bound states through magnon dispersion engineering.

We conclude with several remarks on future directions. First, for $m=2$, an arbitrarily weak local repulsion $U$ changes the asymptotic scaling of the trimer spectrum from the super to the hyper Efimov effect. It would be interesting to investigate the universal crossover between these two scaling laws in the weak-coupling limit. Second, one may consider resonant interactions involving more than two particles or higher partial waves, which may lead to a richer variety of universal few-body bound states. Finally, the rapid decrease of the binding energies with $n$ poses a challenge for the direct observation of successive trimers in experiments. An intriguing possibility is to explore signatures of these new scaling laws in many-body observables through the three-body contact, similar to the case of the super Efimov effect~\cite{Zhang2017Contact}. We leave these directions for future work.

\vspace{5pt}
\textit{Acknowledgement.}
We thank Zong-Yue Hou for helpful discussions. We used ChatGPT (GPT-6.2 Astra) to assist with the scaling analysis and the numerical demonstration. We have verified the derivation, and are responsible for the correctness of this work. This project is supported by the NSFC under grant T2650157, 12374477, 12604404, the Shanghai Rising-Star Program under grant number 24QA2700300, the Quantum Science and Technology-National Science and Technology Major Project 2024ZD0300101, China Postdoctoral Science Foundation under Grant No. 2026M800561, HK GRF Grants No. 17306024, CRF Grants No. C7015-24GF and C4050-23GF, CRS\_HKU701/24, and a RGC Fellowship Award No. HKU RFS2223-7S03, the Xuemin Institute of Advanced Studies at Fudan University, the Shanghai Qiguang Natural Science Development Foundation.

\bibliography{ref.bib}

\end{document}

\title{Supplementary Material: Achieving New Efimov Scaling Laws via Density-of-States Engineering }
  \author{Ning Sun}
  \affiliation{State Key Laboratory of Surface Physics \& Department of Physics \& Center for Field Theory and Particle Physics, Fudan University, Shanghai, 200438, China}
  \affiliation{Department of Physics, The University of Hong Kong, Hong Kong, China}

  \author{Pengfei Zhang}
  \thanks{PengfeiZhang.physics@gmail.com}
  \affiliation{State Key Laboratory of Surface Physics \& Department of Physics \& Center for Field Theory and Particle Physics, Fudan University, Shanghai, 200438, China}
  \affiliation{Hefei National Laboratory, Hefei 230088, China}

  \date{\today}
\begin{abstract}
In this Supplementary Material, we present (1) the derivations of the six trimer scaling laws summarized in TABLE~I of the main text and (2) a proof that the condition $c>1/4$ for the hyper Efimov effect holds for any $U>0$ when $m=2$.
\end{abstract}
\maketitle

\section{Universal scaling of the trimer spectra}

We consider two identical $A$ bosons and a distinguishable particle $D$. For each hopping model $m$ and local potential $U$, we tune the $AD$ interaction at the origin to resonance. With $\Lambda=E_0e^{-s}$ and $X_n=\ln(E_0/B_n)$ as in the main text, the low-energy local densities of states read
\begin{equation}\label{eq:dos}
 \rho_A^{(0)}(\Lambda)\sim\frac{b_2}{s},\qquad
 \rho_A^{(U)}(\Lambda)\sim\frac{1}{U^2b_2 s(\ln s)^2}\quad(U>0),\qquad
 \rho_D^{(m)}(\Lambda)\sim\frac{b_m}{s^{m/2}},
\end{equation}
where $b_0=1/(4\pi J)$, $b_1=1/(2\sqrt{2}\pi J)$, and $b_2=1/(\pi^2J)$. For a noninteracting $AD$ pair, we obtain
\begin{equation}\label{eq:pair}
 \rho_{AD}(\Lambda)
 =\Lambda\int_0^1 dx\,\rho_A^{(U)}(x\Lambda)\rho_D^{(m)}((1-x)\Lambda)
 \sim\Lambda\,\rho_A^{(U)}(\Lambda)\rho_D^{(m)}(\Lambda).
\end{equation}
Here, $s-\ln x\sim s-\ln(1-x)\sim s$ for fixed $0<x<1$ as $s\to\infty$, and neither endpoint is singular.

At resonance, the dimer propagator reads
\begin{equation}\label{eq:T}
 T(-\Lambda)=-\frac{1}{\Lambda h(\Lambda)},\qquad
 h(\Lambda)=\int_0^\infty d\omega\,\frac{\rho_{AD}(\omega)}{\omega(\omega+\Lambda)}.
\end{equation}
Differentiating $h(\Lambda)$ with respect to $s$, setting $\omega=x\Lambda$, and using Eq.~\eqref{eq:pair}, we find
\begin{equation}\label{eq:dh}
 \frac{dh(\Lambda)}{ds}
 =\int_0^\infty d\omega\,\frac{\Lambda\rho_{AD}(\omega)}{\omega(\omega+\Lambda)^2}
 =\int_0^\infty\frac{dx}{(1+x)^2}\frac{\rho_{AD}(x\Lambda)}{x\Lambda}
 \sim\rho_A^{(U)}(\Lambda)\rho_D^{(m)}(\Lambda).
\end{equation}
Here, we have used $\int_0^\infty dx/(1+x)^2=1$ and the logarithmic dependence of the densities of states on energy. Any fixed energy interval away from the threshold contributes only $O(\Lambda)$ to $dh/ds$. Substitution of Eq.~\eqref{eq:dos} gives
\begin{equation}\label{eq:convergence}
 \frac{dh(\Lambda)}{ds}\sim \frac{b_2b_m}{s^{1+m/2}}\quad (U=0),\qquad
 \frac{dh(\Lambda)}{ds}\sim\frac{b_m}{U^2 b_2\,s^{1+m/2}(\ln s)^2}\quad (U>0).
\end{equation}
Thus, $h(\Lambda)$ diverges only for $m=0$ and $U=0$. In the other five cases, $h(0)$ is finite and positive. Its value generally depends on the full microscopic spectra, and we leave it implicit in the prefactors below.

The Wilsonian renormalization group (RG) equation for the atom--dimer coupling reads
\begin{equation}\label{eq:flow}
 \frac{dv_3}{ds}=-\rho_D^{(m)}(\Lambda)-\frac{\rho_A^{(U)}(\Lambda)}{h(\Lambda)}v_3^2.
\end{equation}
Introducing $v_3=-S(s)\tan\phi(s)$, we obtain
\begin{equation}\label{eq:phase}
 \frac{d\phi}{ds}=k(s)-\frac{1}{2}\frac{d\ln S}{ds}\sin(2\phi),\qquad
 k(s)=\sqrt{\frac{\rho_A^{(U)}(\Lambda)\rho_D^{(m)}(\Lambda)}{h(\Lambda)}},\qquad
 S(s)=\frac{\rho_D^{(m)}(\Lambda)}{k(s)}.
\end{equation}
Successive poles of $v_3$ are separated by $\pi$ in $\phi$. The binding energy $B_n$ cuts off the RG flow at $s=X_n+O(1)$. When $|d\ln S/ds|\ll k(s)$ at large $s$, we obtain, for any fixed $s_0\gg1$,
\begin{equation}\label{eq:quant}
 \phi(X_n)\sim\int_{s_0}^{X_n}ds\,k(s)\sim n\pi.
\end{equation}

\clearpage

\subsection{\texorpdfstring{Nearest-neighbor hopping of the $D$ particle ($m=0$)}{Nearest-neighbor hopping of the D particle (m=0)}}

\emph{Absence of the local potential [FIG.~2(a)].---}
We first consider $U=0$. In this case, only the $A$ bosons exhibit long-range hopping. Since $\rho_A^{(0)}(\Lambda)\sim b_2/s$ and $\rho_D^{(0)}(\Lambda)\sim b_0$, Eq.~\eqref{eq:convergence} gives $dh/ds\sim b_0b_2/s$. Integrating over $s$ and substituting the result into Eq.~\eqref{eq:phase}, we obtain
\begin{equation}\label{eq:00-k}
 h(\Lambda)\sim b_0b_2\ln s,\qquad
 k(s)\sim\frac{1}{\sqrt{s\ln s}},\qquad
 S(s)\sim b_0\sqrt{s\ln s}.
\end{equation}
Both $b_0$ and $b_2$ cancel in $k(s)$. Since $d\ln S/ds\sim 1/(2s)\ll k(s)$, Eq.~\eqref{eq:quant} gives
\begin{equation}\label{eq:00-x}
 n\pi\sim\int_{s_0}^{X_n}\frac{ds}{\sqrt{s\ln s}}
 \sim2\sqrt{\frac{X_n}{\ln X_n}},\qquad
 X_n\sim\frac{\pi^2}{4}n^2\ln X_n
 \sim\frac{\pi^2}{2}n^2\ln n.
\end{equation}
To evaluate the integral, we note that differentiating $2\sqrt{s/\ln s}$ with respect to $s$ gives $(1-1/\ln s)/\sqrt{s\ln s}$. Taking the logarithm of $X_n\sim (\pi^2/4)n^2\ln X_n$ gives $\ln X_n-\ln\ln X_n=2\ln n+O(1)$, which allows us to replace $\ln X_n$ by $2\ln n$ to leading order. The additional factor of $\ln n$ compared with the semisuper Efimov effect originates from the logarithmic growth of $h(\Lambda)$.

\emph{Finite local repulsion [FIG.~2(d)].---}
We next introduce a repulsive potential $U$ for the $A$ bosons at the origin. As shown in Eq.~\eqref{eq:convergence}, the suppression of $\rho_A^{(U)}(\Lambda)$ by an additional factor of $(\ln s)^2$ renders $h(0)$ finite even for an arbitrarily weak repulsion. Consequently, we have
\begin{equation}\label{eq:0U-k}
 k(s)\sim\frac{\sqrt{c_{0,U}}}{\sqrt{s}\ln s},\qquad
 S(s)\sim\frac{b_0}{\sqrt{c_{0,U}}}\sqrt{s}\ln s,\qquad
 c_{0,U}=\frac{b_0}{U^2b_2h(0)}.
\end{equation}
The ratio $|d\ln S/ds|/k(s)$ vanishes as $(\ln s)/\sqrt{s}$. Evaluating the phase integral, we find
\begin{equation}\label{eq:0U-x}
 n\pi\sim\sqrt{c_{0,U}}\int_{s_0}^{X_n}\frac{ds}{\sqrt{s}\ln s}
 \sim\frac{2\sqrt{c_{0,U}X_n}}{\ln X_n},\qquad
 X_n\sim\frac{\pi^2}{4c_{0,U}}n^2(\ln X_n)^2
 \sim\frac{\pi^2}{c_{0,U}}n^2(\ln n)^2.
\end{equation}
Here, we have again used $\ln X_n\sim2\ln n$. Comparing Eqs.~\eqref{eq:00-x} and \eqref{eq:0U-x}, we find that the local repulsion changes the power of $\ln n$ from one to two without modifying the bulk dispersion.

\subsection{\texorpdfstring{Long-range hopping of the $D$ particle along one direction ($m=1$)}{Long-range hopping of the D particle along one direction (m=1)}}

\emph{Absence of the local potential [FIG.~2(b)].---}
We now consider the $D$ particle with $1/r^3$ hopping along the $x$ direction and nearest-neighbor hopping along the $y$ direction. The resulting local density of states $\rho_D^{(1)}(\Lambda)\sim b_1/\sqrt{s}$ leads to $dh/ds\sim b_1 b_2/s^{3/2}$. The dimer residue $1/h(0)$ is therefore finite even at $U=0$. Using Eq.~\eqref{eq:phase}, we obtain
\begin{equation}\label{eq:10-k}
 k(s)\sim\frac{\sqrt{c_{1,0}}}{s^{3/4}},\qquad
 S(s)\sim\frac{b_1}{\sqrt{c_{1,0}}}s^{1/4},\qquad
 c_{1,0}=\frac{b_1b_2}{h(0)}.
\end{equation}
Since $d\ln S/ds\sim1/(4s)\ll k(s)$, the accumulated phase is proportional to $X_n^{1/4}$. More explicitly,
\begin{equation}\label{eq:10-x}
 n\pi\sim\sqrt{c_{1,0}}\int_{s_0}^{X_n}\frac{ds}{s^{3/4}}
 \sim4\sqrt{c_{1,0}}X_n^{1/4},\qquad
 X_n\sim\frac{\pi^4}{256c_{1,0}^2}n^4.
\end{equation}

\emph{Finite local repulsion [FIG.~2(e)].---}
In the presence of the local repulsion, $h(\Lambda)$ still approaches a finite constant. The additional logarithmic dependence of $\rho_A^{(U)}(\Lambda)$ now enters the phase integral through the propagation of the spectator $A$ boson. We find
\begin{equation}\label{eq:1U-k}
 k(s)\sim\frac{\sqrt{c_{1,U}}}{s^{3/4}\ln s},\qquad
 S(s)\sim\frac{b_1}{\sqrt{c_{1,U}}}s^{1/4}\ln s,\qquad
 c_{1,U}=\frac{b_1}{U^2b_2h(0)}.
\end{equation}
The condition $|d\ln S/ds|\ll k(s)$ still holds since $(\ln s)/s^{1/4}\to0$. Equation~\eqref{eq:quant} then gives
\begin{equation}\label{eq:1U-x}
 n\pi\sim\sqrt{c_{1,U}}\int_{s_0}^{X_n}\frac{ds}{s^{3/4}\ln s}
 \sim\frac{4\sqrt{c_{1,U}}X_n^{1/4}}{\ln X_n},\qquad
 X_n\sim\frac{\pi^4}{256c_{1,U}^2}n^4(\ln X_n)^4
 \sim\frac{\pi^4}{c_{1,U}^2}n^4(\ln n)^4.
\end{equation}
In the last step, we have used $\ln X_n\sim4\ln n$. The factor of $4$ in $\ln X_n$ cancels the factor of $4$ from the phase integral.

\clearpage

\subsection{\texorpdfstring{Isotropic long-range hopping of both species ($m=2$)}{Isotropic long-range hopping of both species (m=2)}}

For isotropic $1/r^4$ hopping of both species, $h(0)$ is finite for all $U\geq0$. The local repulsion nevertheless changes the scaling of the trimer spectrum.

\emph{Absence of the local potential [FIG.~2(c)].---}
Since $\rho_A^{(0)}(\Lambda)=\rho_D^{(2)}(\Lambda)$ at all energies, the two densities of states cancel exactly in $S(s)$. We thus obtain
\begin{equation}\label{eq:20-k}
 k(s)\sim\frac{\sqrt{c_{2,0}}}{s},\qquad
 S(s)=\sqrt{h(\Lambda)},\qquad
 c_{2,0}=\frac{b_2^2}{h(0)}.
\end{equation}
To check whether we can still use Eq.~\eqref{eq:quant} when $k(s)\propto 1/s$, we evaluate $d\ln S/ds$ using Eq.~\eqref{eq:convergence},
\begin{equation}\label{eq:20-S}
 \frac{d\ln S}{ds}=\frac{1}{2h(\Lambda)}\frac{dh(\Lambda)}{ds}
 \sim\frac{b_2^2}{2h(0)s^2}=\frac{c_{2,0}}{2s^2}.
\end{equation}
The second term in Eq.~\eqref{eq:phase} therefore gives only a finite contribution to the phase. Consequently,
\begin{equation}\label{eq:20-x}
 n\pi\sim\sqrt{c_{2,0}}\int_{s_0}^{X_n}\frac{ds}{s}
 \sim\sqrt{c_{2,0}}\ln X_n,\qquad
 \ln X_n\sim\frac{\pi n}{\sqrt{c_{2,0}}}.
\end{equation}
The binding energies $B_n=E_0e^{-X_n}$ decrease doubly exponentially with $n$, reproducing the super Efimov effect.

\emph{Finite local repulsion [FIG.~2(f)].---}
At $U>0$, the two species still have the same bulk dispersion. Their local densities of states now differ by a factor of $|1-UG_A^{(0)}(\Lambda)|^{-2}$, leading to
\begin{equation}\label{eq:2U-k}
 k(s)\sim\frac{\sqrt c}{s\ln s},\qquad
 S(s)=\sqrt{h(\Lambda)}\,|1-UG_A^{(0)}(\Lambda)|
 \sim\frac{b_2}{\sqrt c}\ln s,\qquad
 c\equiv c_{2,U}=\frac{1}{U^2h(0)}.
\end{equation}
Now $d\ln S/ds\sim 1/(s\ln s)$ is of the same order as $k(s)$. To see how this affects the level spacing, we solve the RG equation directly for $v_3$. To leading order, Eq.~\eqref{eq:flow} becomes
\begin{equation}\label{eq:2U-flow}
 \frac{dv_3}{ds}=-\frac{b_2}{s}-\frac{c}{b_2s(\ln s)^2}v_3^2.
\end{equation}
Introducing $\eta=\ln\ln s$ and writing $v_3=-b_2\ln s\,y(\eta)$, we find $dv_3/ds=-(b_2/s)(y+dy/d\eta)$. This gives
\begin{equation}\label{eq:2U-y}
 \frac{dy}{d\eta}=1-y+cy^2
 =c\left(y-\frac{1}{2c}\right)^2+\frac{c-1/4}{c}.
\end{equation}
The linear term in $y$ originates from the scale dependence of the prefactor $\ln s$ in $v_3$. To see its relation to the phase equation in the main text, we substitute $y=\tan\phi/\sqrt c$ into Eq.~\eqref{eq:2U-y}, which gives
\begin{equation}\label{eq:2U-phase}
 \frac{d\phi}{d\eta}=\sqrt c-\frac12\sin(2\phi).
\end{equation}
Thus, neglecting the second term in Eq.~\eqref{eq:phase} would remove the linear term in Eq.~\eqref{eq:2U-y} and change the leading level spacing. For $c>1/4$, the right-hand side of Eq.~\eqref{eq:2U-y} is strictly positive, and the solution reads
\begin{equation}\label{eq:2U-sol}
 y(\eta)=\frac{1}{2c}+\frac{\sqrt{c-1/4}}{c}
 \tan\!\left[\sqrt{c-1/4}\,(\eta-\eta_*)\right],
\end{equation}
where $\eta_*$ is determined by short-range three-body physics. Successive poles are equally spaced in $\eta$, with a period $\pi/\sqrt{c-1/4}$. Setting $s=X_n$ to leading order, we obtain
\begin{equation}\label{eq:2U-x}
 \ln\ln X_n\sim\frac{\pi n}{\sqrt{c-1/4}}.
\end{equation}
This gives rise to the hyper Efimov effect, in which the binding energies decrease triply exponentially with $n$.

For $U\ll J$, we retain the full dependence on $Ub_2\ln s$. Using $G_A^{(0)}(\Lambda)\sim-b_2\ln s$, we find
\begin{equation}\label{eq:cross}
 \rho_A^{(U)}(\Lambda)=\frac{\rho_A^{(0)}(\Lambda)}{|1-UG_A^{(0)}(\Lambda)|^2}
 \simeq\frac{b_2}{s(1+Ub_2\ln s)^2}.
\end{equation}
For $Ub_2\ln s\ll1$, we recover the density of states at $U=0$ to leading order. The additional suppression in Eq.~\eqref{eq:dos} sets in when $Ub_2\ln s\gg1$. For weak repulsion, the hyper Efimov scaling thus requires sufficiently shallow trimers.

\clearpage

\section{Condition for the hyper Efimov effect}

In this section, we prove that $c>1/4$ for any $U>0$ when both species have the same bare dispersion
\begin{equation}\label{eq:band}
 \epsilon(\bm q)=J\sum_{\bm r\ne\bm 0}\frac{1-\cos(\bm q\cdot\bm r)}{|\bm r|^4}.
\end{equation}
Here, $J>0$ and the lattice spacing is unity. By Eq.~\eqref{eq:2U-k}, it suffices to bound $U^2h(0)$ from above. This step requires information about the entire band.

Denoting the Brillouin zone average by $\langle\cdots\rangle_{\bm q}=\int_{\mathrm{BZ}}d^2\bm q\,(\cdots)/(2\pi)^2$ and using Eqs.~\eqref{eq:pair} and \eqref{eq:T}, we obtain
\begin{equation}\label{eq:h-spectral}
 h(0)=\int_0^\infty dw\int_0^\infty dw'\,
 \frac{\rho_A^{(U)}(w)\rho_D^{(2)}(w')}{(w+w')^2}
 =\left\langle\int_0^\infty dw\,\frac{\rho_A^{(U)}(w)}{[w+\epsilon(\bm q)]^2}\right\rangle_{\bm q}.
\end{equation}
To evaluate the remaining integral in terms of the local Green's function, we define, for $x>0$,
\begin{equation}\label{eq:F}
 F(x)\equiv-\frac{1}{G_A^{(0)}(-x)}
 =\left\langle\frac{1}{x+\epsilon(\bm q)}\right\rangle_{\bm q}^{-1}.
\end{equation}
The dressed Green's function reads $G_A^{(U)}(-x)=-1/[U+F(x)]$. Differentiating with respect to $x$, we obtain
\begin{equation}\label{eq:dG}
 \int_0^\infty dw\,\frac{\rho_A^{(U)}(w)}{(x+w)^2}
 =\frac{dG_A^{(U)}(-x)}{dx}
 =\frac{F'(x)}{[U+F(x)]^2}.
\end{equation}
This includes any discrete state above the band. Substituting into Eq.~\eqref{eq:h-spectral} and using $F(x)>0$, we find
\begin{equation}\label{eq:hbound}
 U^2 h(0)=\left\langle
 \frac{U^2F'(\epsilon(\bm q))}{[U+F(\epsilon(\bm q))]^2}
 \right\rangle_{\bm q}\leq\left\langle F'(\epsilon(\bm q))\right\rangle_{\bm q}.
\end{equation}

Writing $Y=1/[x+\epsilon(\bm q)]$ and suppressing the subscript $\bm q$, we obtain
\begin{equation}\label{eq:concavity}
 F'(x)=\frac{\langle Y^2\rangle}{\langle Y\rangle^2}\geq 1,\qquad
 F''(x)=2\,\frac{\langle Y^2\rangle^2-\langle Y\rangle\langle Y^3\rangle}{\langle Y\rangle^3}\leq0,
\end{equation}
where we have used the Cauchy--Schwarz inequality. Thus, $F'(x)-1$ is nonnegative and decreasing. Since $G_A^{(0)}(-x)$ diverges at threshold, $F(0^+)=0$. At large $x$, Eq.~\eqref{eq:F} gives $F(x)=x+\langle\epsilon\rangle+O(x^{-1})$. It follows that
\begin{equation}\label{eq:sumrule}
 \int_0^\infty dx\,[F'(x)-1]=\left[F(x)-x\right]_{0^+}^{\infty}
 =\langle\epsilon\rangle.
\end{equation}

Keeping only the nearest-neighbor terms in Eq.~\eqref{eq:band} and using $1-\cos q_i\geq 2q_i^2/\pi^2$ for $|q_i|\leq\pi$, we obtain
\begin{equation}\label{eq:lower}
 \epsilon(\bm q)\geq2J(2-\cos q_x-\cos q_y)\geq\frac{4J}{\pi^2}|\bm q|^2.
\end{equation}
Using the monotonicity of $F'(x)$ and extending the integral of $F'-1$ to the entire momentum plane, we find
\begin{equation}\label{eq:plane}
 \begin{aligned}
 U^2h(0)-1
 &\leq\int_{\mathrm{BZ}}\frac{d^2\bm q}{(2\pi)^2}\left[F'(\epsilon(\bm q))-1\right]
 \leq\int_{\mathbb R^2}\frac{d^2\bm q}{(2\pi)^2}\left[F'\!\left(\frac{4J|\bm q|^2}{\pi^2}\right)-1\right]\\
 &=\frac{\pi}{16J}\int_0^\infty dx\,[F'(x)-1]=\frac{\pi}{16J}\langle\epsilon\rangle.
 \end{aligned}
\end{equation}
Finally, the cosine terms in Eq.~\eqref{eq:band} vanish upon averaging over the Brillouin zone. There are $8\ell$ lattice vectors satisfying $\max(|r_x|,|r_y|)=\ell$, each with $|\bm r|\geq\ell$. Consequently,
\begin{equation}\label{eq:mean}
 \langle\epsilon\rangle=J\sum_{\bm r\ne\bm0}\frac{1}{|\bm r|^4}
 \leq J\sum_{\ell=1}^{\infty}\frac{8\ell}{\ell^4}=8J\zeta(3).
\end{equation}
Combining Eqs.~\eqref{eq:plane} and \eqref{eq:mean}, we arrive at
\begin{equation}\label{eq:final}
 U^2h(0)\leq1+\frac{\pi}{2}\zeta(3)<4,\qquad
 c=\frac{1}{U^2h(0)}\geq\frac{1}{1+\frac{\pi}{2}\zeta(3)}>\frac14.
\end{equation}
This proves that the condition for the hyper Efimov effect holds for any $U>0$ in this lattice model.